\documentclass[pdflatex,sn-mathphys-num]{sn-jnl}
\usepackage{graphicx}
\usepackage{amsmath,amssymb,amsfonts}
\usepackage{booktabs}
\usepackage[title]{appendix}
\usepackage{xcolor}

\newcommand{\Oh}{\mathit{Oh}}
\makeatletter\def\addressfont{\reset@font\fontsize{8.5bp}{10.5bp}\selectfont\titraggedcenter}\makeatother

\begin{document}

\title[Explicit corrections for viscosity and ambient gas in the oscillating-drop method]{Explicit Corrections for Finite Viscosity and Ambient Gas to the Lamb and Rayleigh Formulas for the Oscillating-Drop Method}

\author*[1]{\fnm{Suguru} \sur{Shiratori}}\email{sshrator@tcu.ac.jp}
\author[1]{\fnm{Kohei} \sur{Tanimoto}}
\author[2]{\fnm{Yusaku} \sur{Seimiya}}
\author[3]{\fnm{Ken-ichi} \sur{Sugioka}}
\author[4]{\fnm{Hidekazu} \sur{Kobatake}}
\author[5]{\fnm{Shumpei} \sur{Ozawa}}
\author[6]{\fnm{Takehiko} \sur{Ishikawa}}

\affil*[1]{\orgdiv{Department of Mechanical Systems Engineering}, \orgname{Tokyo City University}, \orgaddress{\city{Tokyo}, \postcode{158-8557}, \country{Japan}}}
\affil[2]{\orgdiv{Department of Physics and Chemistry}, \orgname{Gakushuin University}, \orgaddress{\city{Tokyo}, \postcode{171-8588}, \country{Japan}}}
\affil[3]{\orgdiv{Department of Mechanical Systems Engineering}, \orgname{Toyama Prefectural University}, \orgaddress{\city{Toyama}, \postcode{939-0398}, \country{Japan}}}
\affil[4]{\orgdiv{Department of Science of Environmental and Mathematical Modeling, Graduate School of Science and Engineering}, \orgname{Doshisha University}, \orgaddress{\city{Kyotanabe}, \postcode{610-0394}, \country{Japan}}}
\affil[5]{\orgdiv{Department of Advanced Materials Science and Engineering}, \orgname{Chiba Institute of Technology}, \orgaddress{\city{Narashino}, \postcode{275-0016}, \country{Japan}}}
\affil[6]{\orgdiv{Institute of Space and Astronautical Science}, \orgname{Japan Aerospace Exploration Agency (ISAS/JAXA)}, \orgaddress{\city{Tsukuba}, \postcode{305-8505}, \country{Japan}}}

\abstract{\unboldmath%
This study provides explicit corrections to the Rayleigh and Lamb formulas, which the oscillating-drop method uses to obtain the surface tension and the viscosity of a levitated melt from the frequency $\omega$ and the damping rate $\Gamma$ of its shape oscillation. Both formulas assume a weakly viscous drop in vacuum and are biased in opposite directions by two effects: the viscous boundary layer at the drop surface lowers the damping rate, whereas a surrounding gas raises it. By inverting the exact dispersion relation of a viscous drop, the viscosity and the surface tension are expressed as series in $(\Gamma/\omega)^{1/2}$ with closed-form coefficients for every spherical-harmonic degree, and they are also obtained exactly by a one-dimensional root search. The gas contribution is removed beforehand by a closed-form first-order correction requiring only the gas density and viscosity. In vacuum, the Lamb formula underestimates the viscosity by 1--2\,\% for metallic melts and by about 8\,\% for liquid alumina; one correction term is sufficient for metals. In quiescent Ar or He at atmospheric pressure, the gas raises the damping rate of metals by 1.8--4.5\,\% (30\,\% for Si); the two biases therefore partly cancel and must be corrected together. For known gas properties, the closed-form correction leaves an error of at most 0.3\,\% for metals, and the effective gas temperature then limits the accuracy. Noisy synthetic decays confirmed bias removal with little added scatter. A recommended procedure and the conditions under which each correction can be omitted are summarized at the outset.}


\maketitle

\section{Introduction}\label{sec:intro}

Levitation methods provide significant advantages in measuring the thermophysical properties of high-temperature melts. In the absence of a crucible, reactions with the container are avoided; thus, the surface tension and the viscosity can be measured even in the undercooled state. In electrostatic, electromagnetic and aerodynamic levitation (ESL, EML and ADL) on the ground, and in ESL and EML on board the International Space Station, a drop of radius $R$ is excited into a shape oscillation of spherical-harmonic degree $\ell=2$, and the frequency $\omega$ and the damping rate $\Gamma$ are determined from the free decay of the shape recorded with a camera or a photodetector \cite{Rhim1999,Ishikawa2011,Ishikawa2022,Mohr2020,Millot2002}. The surface tension $\sigma$ and the viscosity $\mu=\rho\nu$ are then obtained from Rayleigh's frequency \cite{Rayleigh1879} and Lamb's damping rate \cite{Lamb1881,Lamb1932},
\begin{equation}
  \sigma=\frac{\rho R^{3}\omega^{2}}{\ell(\ell-1)(\ell+2)},\qquad
  \nu=\frac{R^{2}\Gamma}{(\ell-1)(2\ell+1)},
  \label{eq:RL}
\end{equation}
which for $\ell=2$ reduce to the familiar $\sigma=\rho R^{3}\omega^{2}/8$ and $\mu=\rho R^{2}\Gamma/5$.

Lamb derived the damping rate from the viscous dissipation of the inviscid oscillation and noted that the result presupposes a decay time much longer than the period \cite[p.~641]{Lamb1932}. In a real drop, however, the stress-free surface generates vorticity, which is confined to a boundary layer of thickness $\delta=(2\nu/\omega)^{1/2}$; the relative thickness $\delta/R$ gives the first correction omitted in Eq.~\eqref{eq:RL}. Another effect acts in the opposite direction. In EML, ADL and ESL at elevated pressure, the drop is surrounded by a gas, whose viscous stresses add damping. For metallic melts, these two biases are of the same order of magnitude and partly cancel in the Lamb formula; consequently, correcting only one of them can make the result worse.

The exact linear theory of drop oscillations has a long history. Chandrasekhar \cite{Chandrasekhar1959,Chandrasekhar1961} derived the characteristic equation of a viscous globe, and Reid \cite{Reid1960} showed that the same equation governs a drop held by surface tension. Miller and Scriven \cite{MillerScriven1968} and Prosperetti \cite{Prosperetti1980JMec} extended the analysis to a drop in another fluid, and Prosperetti \cite{Prosperetti1977,Prosperetti1980JFM} solved the initial-value problem. These studies provide the frequency and the damping rate for given properties, whereas a measurement requires the inverse relation. The small-viscosity expansions for a drop in another fluid \cite{MillerScriven1968}, which Lu and Apfel \cite{LuApfel1991} carried to second order, reduce to Lamb's damping rate for a free drop. In practice, therefore, Eq.~\eqref{eq:RL} or the irrotational correction $\omega_R^{2}=\omega^{2}+\Gamma^{2}$ \cite{Morrison1981} is applied even to viscous liquids \cite{Kremer2018}, and we are not aware of explicit corrections in terms of the measured quantities.

In the present study, both corrections are expressed in terms of the measured damping rate and frequency. For the convenience of experimenters, the recommended procedure is summarized first in Sect.~\ref{sec:procedure}. The exact dispersion relation is then summarized in Sect.~\ref{sec:exact}. In Sect.~\ref{sec:inversion}, the relation is inverted into series for $\nu$ and $\sigma$, the leading terms are interpreted, and a closed-form correction for a quiescent gas is derived. The accuracy of these corrections is evaluated in Sect.~\ref{sec:accuracy} as a function of the Ohnesorge number and for representative melts, and the exact inversion for viscous melts is described in Sect.~\ref{sec:exactinv}. The application to measured records is discussed in Sect.~\ref{sec:practical}, which precedes the concluding remarks in Sect.~\ref{sec:concl}.

\section{Recommended procedure}\label{sec:procedure}
This section summarizes the procedure for obtaining $\nu$ and $\sigma$ from a measured free decay; the derivation and the accuracy of each step are given in the following sections. The input is the damping rate $\Gamma$ and the angular frequency $\omega$ of the least-damped mode of degree $\ell$, together with the density $\rho$ and the radius $R$ of the sphere of equal volume. The ratio $\zeta=\Gamma/\omega$ of the measured values decides which corrections are needed (Table~\ref{tab:proc}).
\begin{enumerate}
\item \emph{Damping rate and frequency.} The model $d(t)=A\,e^{-\Gamma t}\cos(\omega t+\phi)+d_0$ is fitted to the small-amplitude decay of the shape (Sect.~\ref{sec:scope}) over a window of about $3/\Gamma$ starting at release, that is, at the end of the excitation; for a drop released from rest, the initial transient then biases the viscosity by less than 1\,\% even for viscous melts (Sect.~\ref{sec:synth}). If the components of different azimuthal order $m$ (Sect.~\ref{sec:exact}) are split by a static deformation or a steady rotation, each is fitted with its own $\Gamma_m$ and $\omega_m$, and the averages $\Gamma=\sum_m\Gamma_m/(2\ell+1)$ and $\omega=\sum_m\omega_m/(2\ell+1)$ over all $2\ell+1$ components are used, a peak of a degenerate pair $\pm m$ being counted twice; these averages are free of the first-order effects of the deformation and of the rotation \cite{Suryanarayana1991,Busse1984} (Sect.~\ref{sec:scope}). If not all components are excited, for instance only the $m=0$ mode in ground-based ESL, the frequency is shifted at first order by the deformation and must be corrected with a model of the deformation \cite{Suryanarayana1991}, and the damping rate is biased at the same order.
\item \emph{Surrounding gas.} For a drop in a quiescent gas, the shift $\Delta\lambda_g$ of Eq.~\eqref{eq:gas} is evaluated with $\lambda=-\Gamma+i\omega$ and the gas density and viscosity at the temperature of the drop, and $\Gamma$ and $\omega$ are replaced by $\Gamma_c=\Gamma+\operatorname{Re}\Delta\lambda_g$ and $\omega_c=\omega-\operatorname{Im}\Delta\lambda_g$, Eq.~\eqref{eq:gascorr} (Sect.~\ref{sec:gas}). This closed form leaves an error of up to about 0.3\,\% in the viscosity of metals and 0.2\,\% of oxides (1.2\,\% for Si, where the gas effect exceeds 10\,\%); where a better accuracy is required, or where the gas raises the damping rate by more than about 10\,\%, the perturbative refinement of Sect.~\ref{sec:gas} is applied. This correction does not apply to gas jets, forced gas flows or a rarefied gas below about 10\,kPa (Sect.~\ref{sec:scope}).
\item \emph{Inversion.} The viscosity is the root of $\operatorname{Im}F(\nu)=0$, Eq.~\eqref{eq:imF}, and the surface tension follows from Eq.~\eqref{eq:reF}; this exact inversion (Sect.~\ref{sec:exactinv}) holds up to critical damping (Sect.~\ref{sec:exact}) and costs about 0.1\,ms per point. The series \eqref{eq:nu}--\eqref{eq:sigma}, Eqs.~\eqref{eq:nu2}--\eqref{eq:sigma2} for $\ell=2$, show the size of the correction and can replace the exact inversion with the number of terms given in Table~\ref{tab:proc}.
\item \emph{Charge.} The charge $Q$ of a conducting drop in ESL changes only the restoring force, so that the viscosity of step~3 is unaffected. In the absence of an external field, the surface tension of step~3 is increased by $Q^{2}/[16\pi^{2}\varepsilon_0R^{3}(\ell+2)]$, with $\varepsilon_0$ the permittivity of vacuum; the effect of the levitation field is given in \cite{Rhim1999} (Sect.~\ref{sec:scope}).
\item \emph{Uncertainty.} The uncertainties of $\Gamma$, $\omega$, $R$ and $\rho$ are propagated by Eq.~\eqref{eq:gum} with the sensitivities of Table~\ref{tab:sens} ($\ell=2$). After the gas correction, the relative uncertainty of $\Gamma$ is multiplied by $\Gamma/\Gamma_c$, and $\Gamma_c$ also depends on $R$ and $\rho$ through Eq.~\eqref{eq:gas}; for a large gas effect the input uncertainties are therefore propagated through the whole procedure. The uncertainty of the effective gas temperature is estimated by repeating step~2 with the gas properties at the mean of the drop and chamber temperatures (Sects.~\ref{sec:accgas} and \ref{sec:errprop}).
\end{enumerate}

\begin{table}[t]
  \caption{Conditions for an accuracy of 0.1\,\% ($\ell=2$; $\zeta=\Gamma/\omega$ from the measured values after the gas correction, $\mu_g$: gas viscosity). The last column gives the section where each condition is derived.}
  \label{tab:proc}
  \footnotesize
  \begin{tabular*}{\textwidth}{@{\extracolsep\fill}llll}
  \toprule
  Item & Condition & Typical melts & Sect.\\
  \midrule
  Lamb formula for $\nu$ suffices & $\zeta\lesssim7\times10^{-6}$ & none & \ref{sec:accvac}\\
  Rayleigh formula for $\sigma$ suffices & $\zeta\le0.011$ & metals & \ref{sec:accvac}\\
  Gas correction unnecessary & $\mu_g/\mu\lesssim7\times10^{-4}$, at or below 0.1\,MPa & $\mu\gtrsim0.1$\,Pa\,s in Ar or He & \ref{sec:gas}\\
  \midrule
  Series for $\nu$: 2, 3, 4, 5 terms & $\zeta\le0.0039$, 0.012, 0.039, 0.135 & metals (2), oxides (4) & \ref{sec:accvac}\\
  Series for $\sigma$: 2, 3, 4 terms & $\zeta\le0.033$, 0.078, 0.11 & oxides (2--3) & \ref{sec:accvac}\\
  Exact inversion required & $\zeta>0.11$ & slags & \ref{sec:exactinv}\\
  \bottomrule
  \end{tabular*}
\end{table}

\section{Exact dispersion relation}\label{sec:exact}

A spherical drop of radius $R$, density $\rho$, kinematic viscosity $\nu$ and surface tension $\sigma$ is considered, first in vacuum. A small surface displacement proportional to $Y_\ell^m(\theta,\varphi)\,e^{\lambda t}$, where $Y_\ell^m$ is the spherical harmonic of degree $\ell$ and order $m$ in the polar and azimuthal angles $\theta$ and $\varphi$ and $\lambda=-\Gamma+i\omega$, obeys the linearized Navier--Stokes equations with the kinematic condition, zero tangential stress and the capillary normal-stress condition at the surface. With length in units of $R$ and time in units of $R^{2}/\nu$, $q^{2}=\lambda R^{2}/\nu$ and the Rayleigh frequency becomes
\begin{equation}
  \tilde\omega_R^{2}=\ell(\ell-1)(\ell+2)\frac{\sigma R}{\rho\nu^{2}}=\frac{\ell(\ell-1)(\ell+2)}{\Oh^{2}},
\end{equation}
with the Ohnesorge number $\Oh=\mu/\sqrt{\rho\sigma R}$. The determinant of the three boundary conditions reduces to
\begin{equation}
  \tilde\omega_R^{2}=q^{2}\,\frac{q^{4}+2(\ell-1)(2\ell+1)q^{2}-2Q_\ell q^{2}-4\ell(\ell-1)(\ell+2)Q_\ell}{2Q_\ell-q^{2}},
  \qquad Q_\ell(q)=\frac{q\,i_{\ell+1}(q)}{i_\ell(q)},
  \label{eq:disp}
\end{equation}
where $i_\ell$ is the modified spherical Bessel function of the first kind. Equation~\eqref{eq:disp} is Chandrasekhar's characteristic equation \cite[Eq.~(280)]{Chandrasekhar1961}, written there with the Bessel functions $J_{\ell+1/2}$, with his decay constant replaced by $-\lambda$ and his argument by $x=iq$, so that $xJ_{\ell+3/2}(x)/J_{\ell+1/2}(x)=-Q_\ell(q)$. Since $Q_\ell$ is even in $q$, Eq.~\eqref{eq:disp} depends on $q$ only through $q^{2}$.

Two features of Eq.~\eqref{eq:disp} are essential for the inversion. First, for given $\lambda$ the right-hand side does not contain $\sigma$, so the surface tension follows explicitly once $\nu$ is known. Second, along the least-damped oscillatory branch the ratio $\zeta=\Gamma/\omega$ increases monotonically with $\Oh$, from zero to infinity at the critical value at which the oscillation becomes aperiodic, $\Oh_{\mathrm c}=0.766$, 0.621 and 0.550 for $\ell=2$, 3 and 4 (for $\ell=2$ in agreement with \cite[Eq.~(306)]{Chandrasekhar1961}). This monotonicity was confirmed numerically for $\ell=2$--8. A measured pair $(\Gamma,\omega)$ of the least-damped mode of degree $\ell$ therefore determines $\nu$ and $\sigma$ uniquely.

\section{Explicit corrections}\label{sec:inversion}

\subsection{Small-viscosity form of the dispersion relation}
When the viscosity is small, $|q|\gg1$ and the boundary layer is thin. The modified spherical Bessel functions are then finite sums in $1/q$ times $e^{q}$, apart from terms of relative size $e^{-2q}$, and $Q_\ell$ becomes a rational function of $1/q$. Equation~\eqref{eq:disp} takes the form $\tilde\omega_R^{2}=-q^{4}G_\ell(1/q)$ with
\begin{equation}
  \begin{split}
  G_\ell(x)={}&1+2(\ell-1)(2\ell+1)x^{2}-4(\ell-1)^{2}(\ell+1)x^{3}\\
  &+4(\ell-1)^{3}(\ell+1)x^{4}-2\ell(\ell-7)(\ell-1)^{2}(\ell+1)x^{5}+\dots
  \end{split}
  \label{eq:G}
\end{equation}
(higher terms in Appendix~\ref{app:coef}). The first two terms give $\lambda^{2}+2\Gamma_{\mathrm L}\lambda+\omega_R^{2}=0$ with Lamb's damping rate $\Gamma_{\mathrm L}=(\ell-1)(2\ell+1)\nu/R^{2}$; the term in $x^{3}$ is the first effect of the boundary layer.

\subsection{Viscosity and surface tension from the measured damping rate and frequency}
The measured $\lambda=-\Gamma+i\omega$ is substituted into $\tilde\omega_R^{2}=-q^{4}G_\ell(1/q)$, and the imaginary and real parts are solved for $\nu$ and $\sigma$, respectively, order by order in $\zeta^{1/2}=(\Gamma/\omega)^{1/2}$. With $A=(\ell-1)(2\ell+1)$ and $B=\ell(\ell-1)(\ell+2)$,
\begin{align}
  \nu&=\frac{R^{2}\Gamma}{A}\Bigl[1+c_{1}\zeta^{1/2}+c_{2}\zeta+c_{3}\zeta^{3/2}+c_{4}\zeta^{2}+c_{5}\zeta^{5/2}+O(\zeta^{3})\Bigr],\label{eq:nu}\\
  \sigma&=\frac{\rho R^{3}\omega^{2}}{B}\Bigl[1+d_{3}\zeta^{3/2}+d_{4}\zeta^{2}+d_{5}\zeta^{5/2}+d_{6}\zeta^{3}+O(\zeta^{7/2})\Bigr],\label{eq:sigma}
\end{align}
with
\begin{align}
  c_{1}&=\frac{\sqrt2\,(\ell+1)(\ell-1)^{1/2}}{(2\ell+1)^{3/2}}, &
  c_{2}&=\frac{3(\ell-1)(\ell+1)^{2}}{(2\ell+1)^{3}}, \nonumber\\
  d_{3}&=\frac{2\sqrt2\,(\ell+1)(\ell-1)^{1/2}}{(2\ell+1)^{3/2}}, &
  d_{4}&=\frac{6\ell^{3}+14\ell^{2}+8\ell-1}{(2\ell+1)^{3}},
\end{align}
and $c_3$--$c_5$, $d_5$, $d_6$ in Appendix~\ref{app:coef}. For $\ell=2$,
\begin{align}
  \nu&=\frac{R^{2}\Gamma}{5}\Bigl[1+\frac{3\sqrt{10}}{25}\,\zeta^{1/2}+\frac{27}{125}\,\zeta+\frac{2817\sqrt{10}}{12500}\,\zeta^{3/2}+\frac{2049}{3125}\,\zeta^{2}+\frac{753741\sqrt{10}}{12500000}\,\zeta^{5/2}\Bigr],\label{eq:nu2}\\
  \sigma&=\frac{\rho R^{3}\omega^{2}}{8}\Bigl[1+\frac{6\sqrt{10}}{25}\,\zeta^{3/2}+\frac{119}{125}\,\zeta^{2}-\frac{903\sqrt{10}}{6250}\,\zeta^{5/2}+\frac{234}{3125}\,\zeta^{3}\Bigr].\label{eq:sigma2}
\end{align}

\subsection{Physical meaning of the leading terms}\label{sec:physmean}
Written for the complex eigenvalue, the leading correction is
\begin{equation}
  \lambda=\lambda_{\mathrm L}+(\ell-1)^{2}(\ell+1)\,\frac{\nu}{R^{2}}\,\frac{\delta}{R}\,(1-i)+\dots,\qquad
  \delta=\Bigl(\frac{2\nu}{\omega}\Bigr)^{1/2},
  \label{eq:fwd}
\end{equation}
where $\lambda_{\mathrm L}$ is the root of $\lambda^{2}+2\Gamma_{\mathrm L}\lambda+\omega_R^{2}=0$. The boundary layer thus lowers the damping rate and the frequency by the same absolute amount. Relative to $\Gamma_{\mathrm L}$ this is a change of order $\delta/R$, the term $c_1\zeta^{1/2}=[(\ell^{2}-1)/(2\ell+1)]\,\delta/R$ of Eq.~\eqref{eq:nu}; relative to $\omega_R$ it is smaller by the factor $\Gamma_{\mathrm L}/\omega_R\sim(\delta/R)^{2}$, the term $d_3\zeta^{3/2}$ of Eq.~\eqref{eq:sigma}. The Rayleigh formula is therefore robust because $\omega\gg\Gamma$, not because the boundary layer leaves the frequency untouched. Physically, the stress-free surface lets the tangential velocity adjust and so lowers the dissipation below Lamb's value; a tangential constraint, from a viscous gas or a contaminated surface, raises it. The term $c_2\zeta$ is only the second-order consequence of inverting the first, $c_2=\tfrac32c_1^{2}$ for every $\ell$. For two liquids the boundary layer at the interface dominates the damping \cite{MillerScriven1968}, and for a bubble in a liquid the analogous leading correction was given by Prosperetti \cite[p.~169]{Prosperetti1980JMec}; for a free drop, whose small-viscosity limit has been taken as Lamb's result \cite{MillerScriven1968}, we are not aware of a report of the corresponding correction. The irrotational correction $\omega_R^{2}=\omega^{2}+\Gamma^{2}$ \cite{Morrison1981} misses the boundary-layer term $d_3\zeta^{3/2}$, which dominates for small $\zeta$.

\subsection{Correction for a surrounding gas}\label{sec:gas}
A surrounding gas lowers the frequency through its inertia and adds damping through the viscous stresses on the surface. The exact dispersion relation of a drop in another fluid \cite{MillerScriven1968,Prosperetti1980JMec} contains both effects but couples the unknown properties of the drop with those of the gas. Because the gas contribution is small, it can instead be removed from the measured values beforehand. To first order in the gas stresses (Appendix~\ref{app:gas}), the gas shifts the eigenvalue by
\begin{equation}
  \Delta\lambda_g=\frac{\lambda}{2i\omega(\ell+1)\rho R}
  \left[\frac{\rho_g\lambda R\,\bigl(\ell P+(\ell+1)(2\ell+1)\bigr)}{2\ell+1-P}
  +\frac{2(\ell^{2}-1)(2\ell+1)\mu_g}{R}\right],
  \qquad
  P=\frac{q_g\,k_{\ell+1}(q_g)}{k_{\ell}(q_g)},
  \label{eq:gas}
\end{equation}
where $\lambda=-\Gamma+i\omega$ is formed from the measured values (using them instead of the vacuum eigenvalue changes $\Delta\lambda_g$ only at second order in the gas stresses), $\rho_g$ and $\mu_g$ are the density and viscosity of the gas, $q_g=(\lambda R^{2}\rho_g/\mu_g)^{1/2}$ with $\operatorname{Re}q_g>0$, and $k_\ell$ is the modified spherical Bessel function of the second kind; for $\ell=2$, $P=(q_g^{3}+6q_g^{2}+15q_g+15)/(q_g^{2}+3q_g+3)$. The damping rate and frequency corrected for the gas, that is, those of the same drop in vacuum, are then
\begin{equation}
  \Gamma_c=\Gamma+\operatorname{Re}\Delta\lambda_g,\qquad
  \omega_c=\omega-\operatorname{Im}\Delta\lambda_g,
  \label{eq:gascorr}
\end{equation}
which are inserted in place of the measured $\Gamma$ and $\omega$ into Eqs.~\eqref{eq:nu}--\eqref{eq:sigma} or into the exact inversion of Sect.~\ref{sec:exactinv}. The unknown $\nu$ and $\sigma$ of the melt do not enter Eq.~\eqref{eq:gas}. The physical meaning of Eq.~\eqref{eq:gas} is clarified by its two limits. When the oscillatory boundary layer of the gas is thin ($|q_g|\gg1$), the gas acts through its added mass, which lowers the frequency by the fraction $\ell\rho_g/[2(\ell+1)\rho]$ as in Lamb's inviscid two-fluid result \cite{Lamb1932}, and through the dissipation in its boundary layer, of order $(\rho_g\mu_g\omega)^{1/2}$; this term is the interfacial boundary-layer damping of Miller and Scriven \cite[Eq.~(34)]{MillerScriven1968} in the limit $\rho_g\mu_g\ll\rho\mu$. When the gas density goes to zero, the added damping tends to $\Delta\Gamma_g=15\mu_g/(2\rho R^{2})$ for $\ell=2$, or $3\mu_g/(2\mu)$ relative to the Lamb value, independent of pressure as long as the gas behaves as a continuum (Sect.~\ref{sec:scope}); lowering the pressure therefore reduces the gas damping only partly. The gas correction can thus be omitted at the level of 0.1\,\% only for $\mu_g/\mu\lesssim7\times10^{-4}$, that is, for melts more viscous than about 0.1\,Pa\,s in Ar or He.

Equation~\eqref{eq:gas} evaluates the gas stresses with the irrotational surface motion and thus neglects their coupling with the boundary layer inside the drop, a relative correction of order $\delta/R$ to the gas effect. When this coupling is not negligible, the perturbative refinement provided in the code can be applied, which treats the viscous drop exactly: the determinant of the drop in the gas is expanded about the vacuum eigenvalue obtained from the exact inversion, to first or second order in the gas stresses (Appendix~\ref{app:gas}). This refinement requires no two-fluid eigenvalue computation and takes less than 1\,ms.

\section{Accuracy}\label{sec:accuracy}
\subsection{Drop in vacuum}\label{sec:accvac}
The reference values are the exact roots of Eq.~\eqref{eq:disp}, computed with 30--40 significant digits and confirmed by an independent spectral eigenvalue solver (Appendix~\ref{app:check}). For each $\Oh$ the exact $(\Gamma,\omega)$ are inserted into the truncated Eqs.~\eqref{eq:nu}--\eqref{eq:sigma}, and the result is compared with the input $\nu$ and $\sigma$.

\begin{figure}[t]
  \centering
  \includegraphics{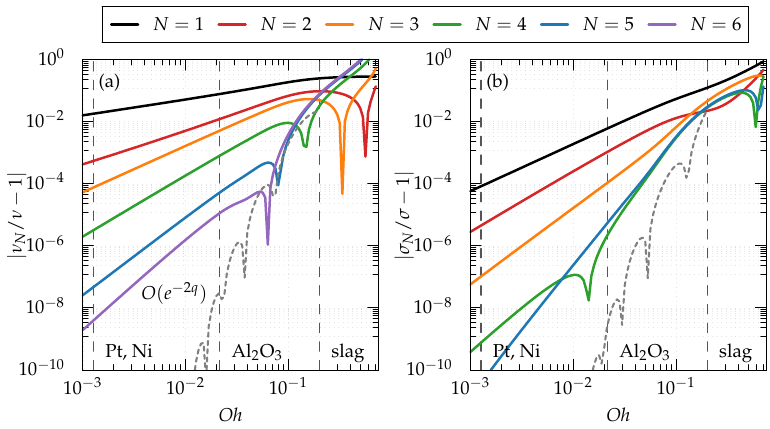}
  \caption{Relative error of (a) the viscosity and (b) the surface tension obtained from the exact $(\Gamma,\omega)$ of an $\ell=2$ oscillation by the series \eqref{eq:nu}--\eqref{eq:sigma} truncated after $N$ terms. $N=1$ is the Lamb (a) or Rayleigh (b) formula. Dashed grey curve: error of the root of the dispersion relation without the exponentially small terms. Sharp dips mark sign changes. Vertical dashed lines: liquid Pt and Ni ($\Oh\approx1.1$--$1.3\times10^{-3}$), Al$_2$O$_3$ and a CaO--Al$_2$O$_3$--SiO$_2$ slag (Table~\ref{tab:melts}).}
  \label{fig:acc}
\end{figure}

Figure~\ref{fig:acc} shows the relative error for $\ell=2$ and $N$ retained terms ($N=1$ is the Lamb or Rayleigh formula). For small $\Oh$ each additional term lowers the error by a factor of order $\zeta^{1/2}$. For an accuracy of 0.1\,\% in $\nu$, one correction term ($N=2$) suffices for $\zeta\le0.0039$ ($\Oh\le0.0022$), $N=3$ for $\zeta\le0.012$, $N=4$ for $\zeta\le0.039$ ($\Oh\le0.024$) and $N=5$ for $\zeta\le0.135$ ($\Oh\le0.09$); the Rayleigh formula gives 0.1\,\% in $\sigma$ for $\zeta\le0.011$ ($\Oh\le0.0065$), which includes the metals, and two, three and four terms of Eq.~\eqref{eq:sigma} for $\zeta\le0.033$, 0.078 and 0.11. The Lamb formula itself, by contrast, is accurate to 0.1\,\% only for $\zeta\lesssim7\times10^{-6}$ ($\Oh\lesssim4\times10^{-6}$), so that the viscosity of practically every melt requires the correction. The series approximates the root of the dispersion relation without the exponentially small terms dropped in Sect.~\ref{sec:inversion}; the error of that root (dashed curve) is $4\times10^{-5}$ in $\nu$ at $\Oh=0.05$ and $2\times10^{-3}$ at $\Oh=0.1$, of the order of these terms, $|e^{-2q}|\approx\exp[-(2\tilde\omega_R)^{1/2}]$. The error of the six-term series is $5\times10^{-5}$ and $4\times10^{-3}$ at these $\Oh$ and reaches several per cent beyond $\Oh\approx0.2$, and the sixth term does not extend the range of 0.1\,\% accuracy. The series is therefore meant for $\zeta\lesssim0.1$, and the exact inversion of Sect.~\ref{sec:exactinv} beyond. The cases $\ell=3$ and 4 behave in the same way.

\subsection{Drop in a gas}\label{sec:accgas}
\begin{figure}[t]
  \centering
  \includegraphics{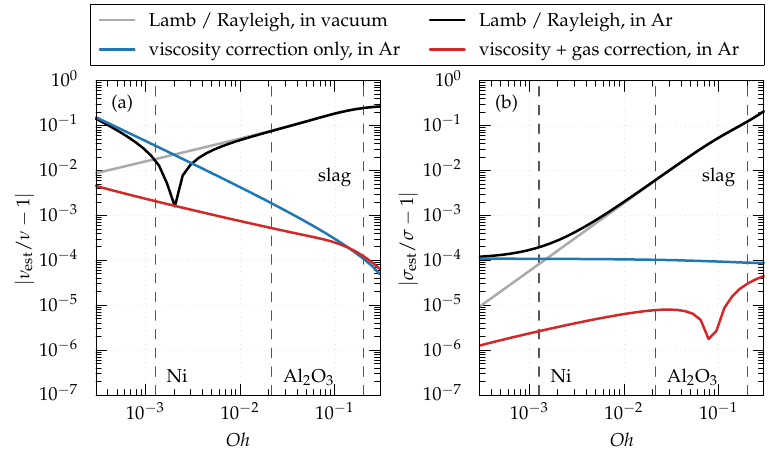}
  \caption{Relative error of (a) the viscosity and (b) the surface tension of a drop in Ar at 0.101\,MPa and 1728\,K ($\ell=2$, $R=1$\,mm, $\rho=7890$\,kg\,m$^{-3}$, $\sigma=1.739$\,N\,m$^{-1}$; $\Oh$ varied through the viscosity of the drop). The measured values are the exact eigenvalues of the drop in the gas. Grey: Lamb/Rayleigh formulas for the same drop in vacuum; black: Lamb/Rayleigh formulas applied to the values measured in Ar; blue: exact inversion (Sect.~\ref{sec:exactinv}) without gas correction; red: the same after the gas correction of Eqs.~\eqref{eq:gas}--\eqref{eq:gascorr}. Vertical dashed lines: $\Oh$ of Ni, Al$_2$O$_3$ and the slag of Table~\ref{tab:melts}.}
  \label{fig:gas}
\end{figure}

For a drop in a gas the reference values are the exact eigenvalues of a viscous drop in a viscous gas (Appendix~\ref{app:gas}). Figure~\ref{fig:gas} shows the errors for a drop with the density and surface tension of Ni in Ar at atmospheric pressure, with $\Oh$ varied through the viscosity of the drop. Applied to values measured in the gas, the Lamb formula (black) contains the two opposite biases, which cancel near $\Oh=2\times10^{-3}$; at smaller $\Oh$ the gas dominates and the viscosity is overestimated. Correcting the boundary layer alone (blue) leaves the gas error, which for $\Oh\lesssim3\times10^{-3}$ exceeds the error of the Lamb formula. With both corrections (red) the error stays below $2.5\times10^{-3}$ for $\Oh\ge10^{-3}$; it is the neglected coupling with the boundary layer inside the drop, and the perturbative refinement to second order reduces it below $10^{-5}$. It should be noted that these accuracies refer to known gas properties. The gas temperature, however, falls from that of the drop towards that of the chamber over a distance of order $R$, the extent of the oscillatory gas layer (0.65\,mm for Ni in Ar). Evaluating the gas properties at the mean of the drop temperature and 300\,K instead of the drop temperature changes the corrected viscosity by 0.35\,\% for Ni and 2.5\,\% for Si in Ar. Consequently, in practice, the gas correction of metals is limited by this uncertainty rather than by the accuracy of Eq.~\eqref{eq:gas}; for oxides, whose closed-form residual is of the same size, the refinement of Sect.~\ref{sec:gas} removes the latter.

\subsection{Melts}
Table~\ref{tab:melts} lists representative melts at their melting or liquidus temperatures with $R=1$\,mm. The metals cluster at $\Oh\approx10^{-3}$, where the Lamb viscosity is 1.6--2.1\,\% low and one correction term brings the error below 0.1\,\%; the Rayleigh surface tension is accurate to about $10^{-4}$. For the oxide melts ($\Oh\approx0.01$--0.02) four terms are needed, and for the slag ($\Oh\approx0.2$) the series does not reach 1\,\%. In Ar at atmospheric pressure the gas raises the damping rate of the metals by 2.4--4.5\,\%, more than the boundary-layer correction, so that the Lamb formula now overestimates their viscosity; after the closed-form gas correction and the exact inversion the error is at most 0.31\,\%. By contrast, liquid Si, with its unusually low viscosity, is an exception: the gas adds 30\,\%, Eq.~\eqref{eq:gas} leaves 1.2\,\%, and the perturbative refinement $2\times10^{-5}$. For the oxide melts and the slag the gas adds less than 1\,\%, and the boundary-layer correction dominates. Slag viscosities measured by ADL with the Lamb formula \cite{Siafakas2018} correspond to $\Oh\approx0.03$--0.1, where the boundary-layer bias alone is 9--19\,\%, comparable to or larger than the quoted uncertainties.

\begin{table}[t]
  \caption{Representative melts at the melting (liquidus) temperature, $R=1$\,mm, $\ell=2$, in vacuum and in Ar at 0.101\,MPa and the temperature of the melt. Relative errors (value/true value $-1$): $e_\nu^{(1)}$, Lamb viscosity; $e_\nu^{(2)}$, viscosity with one correction term of Eq.~\eqref{eq:nu2}; $e_\sigma^{(1)}$, Rayleigh surface tension; $e_\nu^{(\mathrm g)}$, viscosity from the exact inversion after the closed-form gas correction, Eq.~\eqref{eq:gas}. $N_{0.1\%}$: number of terms needed in $\nu$/$\sigma$ for 0.1\,\% in vacuum. $\Delta\Gamma_g/\Gamma$: increase of the damping rate by the gas. In vacuum $e_\nu^{(1)}$, $e_\nu^{(2)}$ and $e_\sigma^{(1)}$ scale approximately as $\Oh^{1/2}$, $\Oh$ and $\Oh^{3/2}$, and $\Oh\propto R^{-1/2}$.}
  \label{tab:melts}
  \footnotesize
  \setlength{\tabcolsep}{2pt}
  \begin{tabular*}{\textwidth}{@{\extracolsep\fill}lrccccccc}
  \toprule
  & & \multicolumn{4}{c}{Vacuum} & \multicolumn{3}{c}{Ar, 0.101\,MPa}\\
  \cmidrule(lr){3-6}\cmidrule(lr){7-9}
  Melt & $10^{3}\Oh$ & $e_\nu^{(1)}$ & $e_\nu^{(2)}$ & $e_\sigma^{(1)}$ & $N_{0.1\%}$ & $\Delta\Gamma_g/\Gamma$ & $e_\nu^{(1)}$ & $e_\nu^{(\mathrm g)}$\\
   &  &  &  &  & $\nu$/$\sigma$ & & & \\
  \midrule
  Si & 0.423 & $-1.0\times10^{-2}$ & $-1.7\times10^{-4}$ & $-1.6\times10^{-5}$ & 2/1 & $+3.0\times10^{-1}$ & $+2.9\times10^{-1}$ & $-1.2\times10^{-2}$\\
  Ir$^{\mathrm{a}}$ & 1.05 & $-1.6\times10^{-2}$ & $-4.4\times10^{-4}$ & $-6.2\times10^{-5}$ & 2/1 & $+2.6\times10^{-2}$$^{\dagger}$ & $+9.5\times10^{-3}$ & $-1.2\times10^{-3}$\\
  Pt & 1.12 & $-1.7\times10^{-2}$ & $-4.8\times10^{-4}$ & $-6.9\times10^{-5}$ & 2/1 & $+2.5\times10^{-2}$$^{\dagger}$ & $+7.2\times10^{-3}$ & $-1.2\times10^{-3}$\\
  Ni & 1.27 & $-1.8\times10^{-2}$ & $-5.4\times10^{-4}$ & $-8.3\times10^{-5}$ & 2/1 & $+3.6\times10^{-2}$ & $+1.7\times10^{-2}$ & $-2.1\times10^{-3}$\\
  Zr$^{\mathrm{a}}$ & 1.54 & $-2.0\times10^{-2}$ & $-6.7\times10^{-4}$ & $-1.1\times10^{-4}$ & 2/1 & $+3.8\times10^{-2}$$^{\dagger}$ & $+1.7\times10^{-2}$ & $-2.4\times10^{-3}$\\
  Ti$^{\mathrm{a}}$ & 1.73 & $-2.1\times10^{-2}$ & $-7.5\times10^{-4}$ & $-1.3\times10^{-4}$ & 2/1 & $+4.1\times10^{-2}$ & $+1.9\times10^{-2}$ & $-2.9\times10^{-3}$\\
  \addlinespace
  Tb$_2$O$_3$ & 11.6 & $-5.6\times10^{-2}$ & $-6.0\times10^{-3}$ & $-2.4\times10^{-3}$ & 4/2 & $+6.2\times10^{-3}$$^{\dagger}$ & $-5.0\times10^{-2}$ & $-1.1\times10^{-3}$\\
  Al$_2$O$_3$ & 21.5 & $-7.8\times10^{-2}$ & $-1.2\times10^{-2}$ & $-6.0\times10^{-3}$ & 4/3 & $+5.2\times10^{-3}$$^{\dagger}$ & $-7.3\times10^{-2}$ & $-1.4\times10^{-3}$\\
  Slag$^{\mathrm{c}}$ & 201 & $-2.5\times10^{-1}$ & $-9.6\times10^{-2}$ & $-1.2\times10^{-1}$ & --/-- & $+3.0\times10^{-4}$ & $-2.5\times10^{-1}$ & $-3.7\times10^{-4}$\\
  \botrule
  \end{tabular*}
  \footnotetext{Sources: Si \cite{Mukai2000,Millot2008,Sato2003}; $^{\mathrm a}$\cite{Ishikawa2011}; Ni \cite{Ishikawa2004Ni,Ishikawa2012}; Pt \cite{Ishikawa2011,Seimiya2023,Ishikawa2012}, viscosity from the Arrhenius fit of \cite{Ishikawa2012} (consistent with \cite{Nawer2023}); Tb$_2$O$_3$, Al$_2$O$_3$ \cite{Ishikawa2022}; $^{\mathrm c}$SiO$_2$--Al$_2$O$_3$--CaO (20--30--50 mass\,\%) at the liquidus; density and surface tension estimated by the method of Mills et al.\ \cite{Mills2011}, viscosity read from Fig.~2 of \cite{Siafakas2018ISIJ}. Gas properties: \cite{Lemmon2004,Bell2014}; $^{\dagger}$extrapolated above 2000\,K.}
\end{table}

\section{Exact inversion for viscous melts}\label{sec:exactinv}
Where the series is insufficient, Eq.~\eqref{eq:disp} is solved directly, using the two features noted in Sect.~\ref{sec:exact}. Write the right-hand side of Eq.~\eqref{eq:disp} as $F(\nu)$, evaluated with the measured $\lambda=-\Gamma+i\omega$ and $q^{2}=\lambda R^{2}/\nu$. Since the left-hand side is real and positive, the viscosity is the value at which $F$ becomes real,
\begin{equation}
  \mathrm{Im}\,F(\nu)=0 ,
  \label{eq:imF}
\end{equation}
and the surface tension then follows without iteration,
\begin{equation}
  \sigma=\frac{\rho\nu^{2}}{\ell(\ell-1)(\ell+2)R}\,\mathrm{Re}\,F(\nu) .
  \label{eq:reF}
\end{equation}
Equation~\eqref{eq:imF} is one real equation for one real unknown. Its root lies above the Lamb value $R^{2}\Gamma/A$ (by at most a factor 1.41 for $\ell=2$ and 2 for $\ell=4$); stepping upwards from the Lamb value until $\mathrm{Im}\,F$ changes sign gives a bracket for Brent's method; a scan of $\mathrm{Im}\,F$ found no other root for $\ell=2$--4. With exponentially scaled Bessel functions the Python implementation (NumPy and SciPy only; see Code availability) reproduces the high-precision roots for $10^{-4}\le\Oh\le0.98\,\Oh_{\mathrm c}$ to better than $10^{-13}$ in about 0.1\,ms per point. The exact inversion can therefore be used throughout; the series shows the size of the correction.

\section{Practical aspects}\label{sec:practical}
\subsection{Propagation of measurement errors}\label{sec:errprop}
Dimensional analysis gives the inversion the form $\nu=R^{2}\omega\,f(\zeta)$ and $\sigma=\rho R^{3}\omega^{2}g(\zeta)$ with $\zeta=\Gamma/\omega$. Only the split between $\Gamma$ and $\omega$ differs from Eq.~\eqref{eq:RL}:
\begin{equation}
  \frac{\partial\ln\nu}{\partial\ln\Gamma}=S_\nu,\quad \frac{\partial\ln\nu}{\partial\ln\omega}=1-S_\nu,\qquad
  \frac{\partial\ln\sigma}{\partial\ln\Gamma}=S_\sigma,\quad \frac{\partial\ln\sigma}{\partial\ln\omega}=2-S_\sigma,
\end{equation}
with $S_\nu=\mathrm d\ln f/\mathrm d\ln\zeta$ and $S_\sigma=\mathrm d\ln g/\mathrm d\ln\zeta$; the Lamb and Rayleigh formulas correspond to $S_\nu=1$ and $S_\sigma=0$ (Table~\ref{tab:sens}). To first order, with relative standard uncertainties $u(\cdot)$ and the covariance $u(\Gamma,\omega)$ of the logarithms,
\begin{align}
  u^{2}(\nu)&=4u^{2}(R)+S_\nu^{2}u^{2}(\Gamma)+(1-S_\nu)^{2}u^{2}(\omega)+2S_\nu(1-S_\nu)\,u(\Gamma,\omega),\nonumber\\
  u^{2}(\sigma)&=u^{2}(\rho)+9u^{2}(R)+S_\sigma^{2}u^{2}(\Gamma)+(2-S_\sigma)^{2}u^{2}(\omega)+2S_\sigma(2-S_\sigma)\,u(\Gamma,\omega),
  \label{eq:gum}
\end{align}
when $R$ and $\rho$ are independent. If $\rho$ is obtained from the mass $M$ and the imaged volume, $\sigma=3M\omega^{2}g(\zeta)/(4\pi)$ does not depend on $R$ at all. For $\ell=2$ and $\Oh\le0.1$, $S_\nu$ lies between 1 and 1.14 and $S_\sigma\le0.08$. Because $\omega$ is measured far more precisely than $\Gamma$ (for example 0.4\,\% against 10\,\% in a recent ESL uncertainty budget \cite{Watanabe2025}), the corrected viscosity has practically the uncertainty of the Lamb viscosity: the correction removes a one-signed systematic error at little cost in precision. The gas correction adds the uncertainty of the computed gas damping, which is dominated by the effective gas temperature (Sect.~\ref{sec:accgas}). Moreover, because a damping rate fixed by the gas properties is subtracted, the relative uncertainty of $\Gamma_c$ is that of $\Gamma$ multiplied by $\Gamma/\Gamma_c$, a factor of 1.04 for Ni and 1.3 for Si in Ar, and $\Gamma_c$ also depends on $R$ and $\rho$ through Eq.~\eqref{eq:gas}. For Si in Ar, with relative uncertainties of 1\,\% in $\Gamma$, 0.05\,\% in $\omega$, 0.65\,\% in $R$ and 2\,\% in $\rho$, a Monte Carlo propagation through the whole procedure gives 2.4\,\% in $\nu$ instead of the 1.6\,\% of Eq.~\eqref{eq:gum}; for Ni the two agree within 0.1\,\%.

\begin{table}[h]
  \caption{Sensitivities $S_\nu=\partial\ln\nu/\partial\ln\Gamma$ and $S_\sigma=\partial\ln\sigma/\partial\ln\Gamma$ of the exactly inverted properties, $\ell=2$; the sensitivities to $\omega$ are $1-S_\nu$ and $2-S_\sigma$.}
  \label{tab:sens}
  \footnotesize
  \begin{tabular*}{\textwidth}{@{\extracolsep\fill}lrrrrrrrrrrr}
  \toprule
  $\Oh$ & 0.001 & 0.003 & 0.01 & 0.03 & 0.1 & 0.2 & 0.3 & 0.4 & 0.5 & 0.6 & 0.7\\
  \midrule
  $S_\nu$ & 1.008 & 1.015 & 1.029 & 1.061 & 1.135 & 1.089 & 1.045 & 1.024 & 1.012 & 1.006 & 1.002\\
  $S_\sigma$ & 0.000 & 0.001 & 0.003 & 0.016 & 0.078 & 0.171 & 0.331 & 0.562 & 0.864 & 1.234 & 1.671\\
  \botrule
  \end{tabular*}
\end{table}

\subsection{Free decays: initial transient and noise}\label{sec:synth}
\begin{figure}[t]
  \centering
  \includegraphics{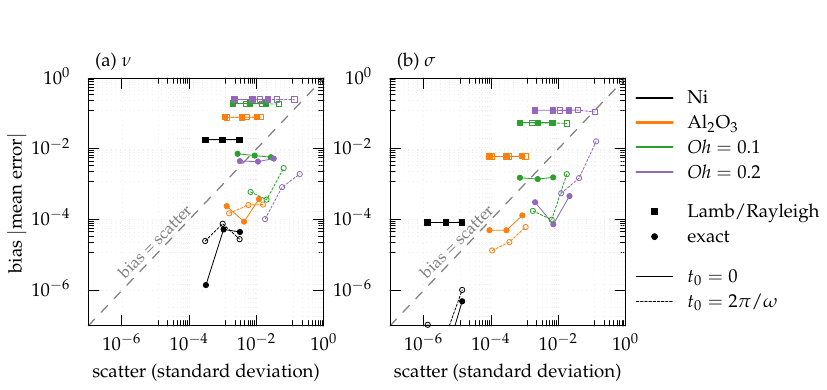}
  \caption{Systematic and statistical errors of (a) the viscosity and (b) the surface tension from synthetic free decays: bias (absolute value of the mean relative error) against scatter (standard deviation), 400 realizations per point. Points connected by a line: noise levels $\varepsilon=0.003$, 0.01 and 0.03. Squares: Lamb and Rayleigh formulas; circles: exact inversion; filled symbols and solid lines: window starting at release; open symbols and dashed lines: one period later. Above the diagonal the bias dominates; biases below about 0.1 times the scatter are not resolved.}
  \label{fig:syntherr}
\end{figure}

The inversion uses the least-damped normal mode, which a free decay approaches only after the vorticity generated at the surface has spread through the boundary layer \cite{Prosperetti1977,Prosperetti1980JFM}. In order to test the whole chain from a record of a drop in vacuum to $\nu$ and $\sigma$, synthetic records were generated and analysed. The exact response of an $\ell=2$ drop released from rest (least-damped mode plus transient) was computed by Laplace transform and sampled at 5\,kHz as in the ISS-ELF \cite{Ishikawa2022}, and white Gaussian noise of standard deviation $\varepsilon\,d(0)$ was added. A damped sinusoid was fitted over a window of length $3/\Gamma$ starting at release or one period later, and the fitted $(\Gamma,\omega)$ were inverted. Four cases were considered, Ni and Al$_2$O$_3$ at their melting points and a viscous melt at $\Oh=0.1$ and 0.2, each with 400 realizations at $\varepsilon=0.003$, 0.01 and 0.03. Figure~\ref{fig:syntherr} compares the bias with the scatter.

The following three results were obtained. First, the Lamb bias exceeds the scatter of a single record even for Ni ($-1.80\,\%$ against $\pm0.10\,\%$ at $\varepsilon=0.01$), so that it appears as a systematic offset in repeated measurements. Second, the exact inversion removes the bias; relative to its mean, its scatter exceeds that of the Lamb value only by the factor $S_\nu$, as Eq.~\eqref{eq:gum} predicts. Third, the initial transient matters only for viscous melts: for a window starting at release it biases the viscosity by less than 1\,\% up to $\Oh=0.2$, an order of magnitude below the Lamb bias. Starting one period later removes this bias, but for $\Oh\approx0.1$--0.2 it leaves only 40\,\% and 17\,\% of the amplitude and increases the scatter several times, so that the window should then start at release. These tests represent the ideal limit of a single unsplit mode.

\subsection{Limitations}\label{sec:scope}
The analysis assumes a force-free spherical drop of uniform properties that oscillates with small amplitude in a single mode, in vacuum or in a quiescent gas. Departures from this idealization have their own corrections, which are applied to the measured values before the inversion.

\emph{Frequency shifts.} A normal stress proportional to the displacement, such as the electrical stress on a charged conducting drop in ESL, changes only the restoring term of Eq.~\eqref{eq:disp}; the viscosity from Eq.~\eqref{eq:imF} is unaffected, and Eq.~\eqref{eq:reF} is corrected for the charge in the usual way \cite{Rhim1999}. Static deformation and rotation split the frequency into its $m$ components \cite{Suryanarayana1991,Busse1984,Millot2002}. For an axisymmetric deformation the frequencies averaged over $m$ equal that of the spherical drop to first order in the deformation \cite{Suryanarayana1991}. Rotation at the rate $\Omega$ splits the $\pm m$ components through the Coriolis force at first order in $\Omega$, which cancels in their average, and changes the $m=0$ frequency at order $\Omega^{2}$ \cite{Busse1984}; a slow steady rotation therefore need not be suppressed, its effect on the averaged values being of order $(\Omega/\omega)^{2}$. These corrections refer to the frequency of an undeformed, non-rotating drop and are applied to $\omega$.

\emph{Mode splitting.} The damping rates of the $m$ components of a deformed or rotating drop need not be equal either. To first order, however, the shifts of the eigenvalues $\lambda_m=-\Gamma_m+i\omega_m$ caused by a small deformation without change of volume, or by the Coriolis force, sum to zero over the $2\ell+1$ components: the diagonal elements of a perturbation of angular degree $L\ge1$ cancel in the sum over $m$, and the Coriolis shift is proportional to $m$. Resolved components should therefore be fitted separately, and their $\Gamma$ and $\omega$ averaged over the $2\ell+1$ values of $m$; an incomplete set of components, such as the $m=0$ mode alone, retains the first-order shift. If the components are not resolved, a single damped sinusoid gives a biased $\Gamma$: when they share the damping rate and differ in frequency by $\delta\omega$, the bias is about $0.6(\delta\omega/\Gamma)^{2}$ for a decay from release, as found from fits to synthetic decays. Keeping this below $10^{-3}$ requires $\delta\omega\lesssim0.04\Gamma$, about 0.02\,Hz for Ni, a demanding condition on the ground.

\emph{Clean surface.} The boundary-layer correction assumes a stress-free surface. A surface elasticity $E$ leaves it unchanged only if $E\ll\mu\omega R$, about $6\times10^{-3}$\,N\,m$^{-1}$ for Ni with $R=1$\,mm, and a surface shear viscosity $\mu_s$ only if $\mu_s\ll\mu R$. Adsorbed oxygen or sulphur can exceed this; such a layer constrains the tangential motion and raises the damping \cite{LuApfel1991,Tian1995}, like the gas, and the present correction then does not apply.

\emph{Gas.} Equation~\eqref{eq:gas} requires a quiescent continuum gas and walls far compared with the oscillatory gas layer. For Ar at 1728\,K and $R=1$\,mm, the Knudsen number based on $R$ is about 0.006 at 10\,kPa and 0.06 at 1\,kPa. Below about 10\,kPa rarefaction can therefore no longer be excluded and Eq.~\eqref{eq:gas} is not justified, although the gas damping is not yet negligible; only in high vacuum is the gas damping negligible, and Eq.~\eqref{eq:gas} must then not be applied. The equation applies to ESL at elevated pressure and to ESL and EML in microgravity, but not to the forced gas flow of ground-based EML or the jet of ADL, which need models of the flow. On the ground, a hot drop in a gas also drives buoyant convection, with a velocity of order $(gR\,\Delta T/T)^{1/2}\approx0.1$\,m\,s$^{-1}$ and a Reynolds number of about 0.3 for Ni in Ar; its effect on the gas damping is not included.

\emph{Internal flow.} Internal flows, driven for example by thermocapillary stresses under laser heating, can shift and split the damping rates of the $m$ components; their effect is not included in the present corrections.

\emph{Amplitude and temperature.} Nonlinear effects of the amplitude, such as the decrease of the frequency with the square of the amplitude \cite{Basaran1992}, must stay well below the 1--2\,\% correction for metals \cite{Hosseinzadeh2017}, and for a drop with a non-uniform temperature the inverted properties are effective values.

\section{Concluding remarks}\label{sec:concl}
Explicit corrections to the Lamb and Rayleigh formulas have been derived for the two effects that bias them in opposite directions, namely the boundary layer inside the drop and a surrounding gas, in terms of the measured damping rate and frequency. By inverting the exact dispersion relation of a viscous drop, the viscosity and the surface tension were expressed as series in $\zeta^{1/2}=(\Gamma/\omega)^{1/2}$ with closed-form coefficients for every degree $\ell$, and they were also obtained exactly by a one-dimensional root search. The leading term represents the vortical boundary layer at the surface, which lowers the damping rate and the frequency by the same absolute amount. Consequently, the Lamb formula underestimates the viscosity by 1--2\,\% for metallic melts, by about 8\,\% for liquid alumina and by 25\,\% for a slag, whereas the Rayleigh formula remains accurate to about $10^{-4}$ for metals. A quiescent gas adds damping of the opposite sign, which is of similar size for metallic melts. This effect is removed by the closed-form first-order correction, refined where necessary, after which the effective gas temperature dominates the uncertainty.

From the viewpoint of experimental practice, the Lamb formula should be replaced by the corrected series or the exact inversion for practically every melt, and for metallic melts in a gas the gas correction should always be applied together with the boundary-layer correction; the procedure is summarized in Sect.~\ref{sec:procedure} and Table~\ref{tab:proc}. Damping rates affected by gas jets or internal flows are outside the scope of the present corrections. Reporting the measured damping rate, frequency, radius and mass along with the derived properties would allow such data to be re-evaluated.

\bmhead{Acknowledgements}
This study was partly supported by the Grant-in-Aid for Front Loading Research from the Advisory Committee for Space Utilization Research in ISAS/JAXA. The authors (SS and SO) acknowledge the support from Inter-University Collaborative Innovation Research Grant from Tokyo City University. One of the authors (SS) expresses appreciation for the support from Yuu Kawashima, M.D.

\section*{Declarations}
\begin{itemize}
\item Funding: This study was partly supported by the Grant-in-Aid for Front Loading Research from the Advisory Committee for Space Utilization Research in ISAS/JAXA and by the Inter-University Collaborative Innovation Research Grant from Tokyo City University.
\item Competing interests: The authors have no competing interests to declare.
\item Data availability: The data of Figs.~\ref{fig:acc}--\ref{fig:syntherr} and \ref{fig:eigcheck} and of Tables~\ref{tab:melts}--\ref{tab:sens} and the scripts that generate them are available from the corresponding author on reasonable request; the data files and the exact two-fluid eigenvalue code are also provided as electronic supplementary material of the journal version.
\item Code availability: The inversion code is available from the corresponding author on request and is provided as electronic supplementary material of the journal version. The spectral eigenvalue solver of Appendix~\ref{app:check}, LAMBDA (C++, MIT licence), is available at \url{https://github.com/sugurushiratori/Kawasemi-Lambda} and archived at Zenodo, \url{https://doi.org/10.5281/zenodo.24429697} (version 1.0.0).
\end{itemize}

\begin{appendices}
\section{Coefficients for general degree}\label{app:coef}
The small-viscosity form of the dispersion relation, $\tilde\omega_R^{2}=-q^{4}G_\ell(1/q)$, has
\begin{align}
  G_\ell(x)={}&1+2(\ell-1)(2\ell+1)x^{2}-4(\ell-1)^{2}(\ell+1)x^{3}+4(\ell-1)^{3}(\ell+1)x^{4}\nonumber\\
  &-2\ell(\ell-7)(\ell-1)^{2}(\ell+1)x^{5}-2(\ell-1)^{2}(\ell+1)(9\ell^{2}-11\ell-4)x^{6}\nonumber\\
  &+\tfrac12(\ell-1)^{2}(\ell+1)(\ell^{4}+18\ell^{3}-133\ell^{2}+10\ell+32)x^{7}\nonumber\\
  &+2(\ell-1)^{2}(\ell+1)(\ell^{4}+38\ell^{3}-68\ell^{2}-33\ell+8)x^{8}+O(x^{9}),
\end{align}
which for $\ell=2$ reads $1+10x^{2}-12x^{3}+12x^{4}+60x^{5}-60x^{6}-480x^{7}-60x^{8}$. The remaining coefficients of Eqs.~\eqref{eq:nu}--\eqref{eq:sigma} are, with $a=\ell-1$ and $b=2\ell+1$,
\begin{align}
  c_{3}&=\frac{\sqrt2\,(\ell+1)(29\ell^{4}+56\ell^{3}+4\ell+19)}{4\,a^{1/2}b^{9/2}},\nonumber\\
  c_{4}&=\frac{(\ell+1)(28\ell^{6}+36\ell^{5}+2\ell^{4}+15\ell^{3}+72\ell^{2}+22\ell-13)}{a\,b^{6}},\nonumber\\
  c_{5}&=\sqrt2\,(\ell+1)\,\frac{1783\ell^{8}+3088\ell^{7}-3456\ell^{6}-8120\ell^{5}-3398\ell^{4}}{32\,a^{3/2}b^{15/2}}\nonumber\\
  &\quad+\sqrt2\,(\ell+1)\,\frac{-3840\ell^{3}-7496\ell^{2}-2480\ell+591}{32\,a^{3/2}b^{15/2}},\nonumber\\
  d_{5}&=\frac{\sqrt2\,(\ell+1)(13\ell^{4}-24\ell^{3}-60\ell^{2}-40\ell+3)}{2\,a^{1/2}b^{9/2}},\nonumber\\
  d_{6}&=\frac{2(\ell+1)^{2}(16\ell^{4}+4\ell^{3}-37\ell^{2}-38\ell+1)}{b^{6}}.
\end{align}
They were obtained by computer algebra (expansion of the ratio of the finite asymptotic sums of $i_{\ell+1}$ and $i_\ell$, then order-by-order inversion) and checked against separate inversions for $\ell=2$, 3 and 4. Numerical values are given in Table~\ref{tab:coef}.
\begin{table}[h]
  \caption{Coefficients of the series \eqref{eq:nu} and \eqref{eq:sigma}.}
  \label{tab:coef}
  \footnotesize
  \begin{tabular*}{\textwidth}{@{\extracolsep\fill}lrrrrrrrrr}
  \toprule
  $\ell$ & $c_1$ & $c_2$ & $c_3$ & $c_4$ & $c_5$ & $d_3$ & $d_4$ & $d_5$ & $d_6$\\
  \midrule
  2 & 0.37947 & 0.21600 & 0.71265 & 0.65568 & 0.19068 & 0.75895 & 0.95200 & $-0.45689$ & 0.07488\\
  3 & 0.43196 & 0.27988 & 0.61268 & 0.51727 & 0.38741 & 0.86392 & 0.90671 & $-0.07934$ & 0.26057\\
  4 & 0.45361 & 0.30864 & 0.57261 & 0.48375 & 0.42597 & 0.90722 & 0.87654 & 0.07000 & 0.33955\\
  \botrule
  \end{tabular*}
\end{table}

\section{Verification by the eigenvalue problem}\label{app:check}
The reference roots of Sect.~\ref{sec:accuracy} were obtained in two ways that share no code and no intermediate result.

\emph{Determinant.} The poloidal solution of the linearized Navier--Stokes equations regular at the centre is the sum of a potential part $\propto r^{\ell}Y_\ell^m$ and a vortical part $\propto i_\ell(qr)Y_\ell^m$ \cite{Chandrasekhar1961}. Inserting it with the surface displacement into the kinematic condition, the two tangential-stress conditions (which coincide for a poloidal field) and the normal-stress condition at $r=R$ gives a $3\times3$ linear system; its determinant was evaluated with 30--40 significant digits (mpmath) and its root $\lambda$ found by the secant method. This determinant reduces to Eq.~\eqref{eq:disp}.

\begin{figure}[h]
  \centering
  \includegraphics{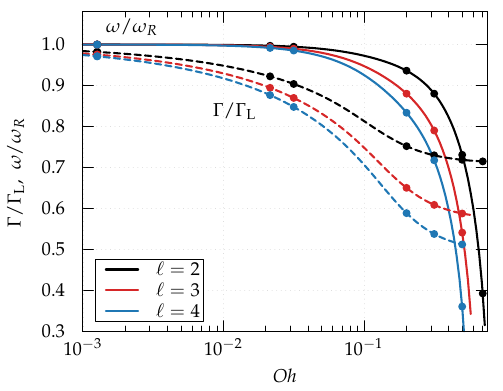}
  \caption{Verification of the exact roots: damping rate and frequency of the least-damped mode, normalized by the Lamb and Rayleigh values, for $\ell=2$--4. Lines: exact roots of Eq.~\eqref{eq:disp} (solid: $\omega/\omega_R$, dashed: $\Gamma/\Gamma_{\mathrm L}$); symbols: spectral eigenvalue solver LAMBDA with $N_r=48$. The two agree to $5\times10^{-13}$ or better.}
  \label{fig:eigcheck}
\end{figure}

\emph{Spectral solver.} The second method discretizes the linearized Navier--Stokes equations in the drop directly and solves the resulting matrix eigenvalue problem; it uses neither the Bessel-function solution nor the determinant. For a spherical drop the poloidal perturbation of degree $\ell$ reduces to ordinary differential equations in $r$ for the radial and tangential velocity amplitudes and the pressure, with the surface displacement as one further unknown; the angular dependence is given exactly by $Y_\ell^m$, so the eigenvalues do not depend on $m$. The three radial functions are expanded in Chebyshev polynomials of the parity of $r^{\ell-1}$ and $r^{\ell}$ and the equations are collocated; at the surface the momentum equations are replaced by the two stress conditions, and the kinematic condition adds one row for the surface displacement. All eigenvalues of the resulting generalized eigenvalue problem are computed by the QZ algorithm, and the least-damped root of degree $\ell$ is refined by inverse iteration with the shift updated by a Rayleigh quotient. The results were obtained with $N_r=48$ Chebyshev polynomials per variable; the solver (LAMBDA) is available as stated under Code availability. The two methods agree (Fig.~\ref{fig:eigcheck}) to $5\times10^{-13}$ or better in $\Gamma$ and $7\times10^{-14}$ in $\omega$ for the 22 oscillatory roots shown in the figure ($\ell=2$--4, $1.26\times10^{-3}\le\Oh\le0.7$), close to the rounding level of double precision.

\section{Derivation of the gas correction}\label{app:gas}
To first order in the gas stresses, the gas acts on the drop only through the stresses that it exerts on the surface, and these may be evaluated with the surface motion of the drop in vacuum. Since the vortical layer inside the drop is thin, this motion is, to leading order, that of the irrotational mode: for the surface displacement $r=R+aY_\ell\,e^{\lambda t}$, the surface velocity is $\boldsymbol u=\lambda a\,\boldsymbol\xi\,e^{\lambda t}$ with the mode shape $\boldsymbol\xi=Y_\ell\boldsymbol e_r+\ell^{-1}R\nabla_{\!s}Y_\ell$ ($\nabla_{\!s}$ the surface gradient).

\emph{Gas flow.} The linearized gas flow obeys $\rho_g\lambda\boldsymbol u=-\nabla p+\mu_g\nabla^{2}\boldsymbol u$, $\nabla\cdot\boldsymbol u=0$. The poloidal solution that decays at infinity is the sum of a potential part, $\nabla(r^{-(\ell+1)}Y_\ell)$ with the pressure $p=-\rho_g\lambda\phi$, and a vortical part $\nabla\times\nabla\times\bigl(\boldsymbol e_r\,r\,k_\ell(q_gr/R)Y_\ell\bigr)$, where $q_g^{2}=\lambda R^{2}\rho_g/\mu_g$. The two amplitudes follow from the continuity of both velocity components at $r=R$ (no slip), and the traction that the gas exerts on the surface, $\boldsymbol\tau=\boldsymbol\sigma_g\cdot\boldsymbol e_r$ with normal and tangential parts $\tau_{rr}=\lambda a\,s_n Y_\ell$ and $\boldsymbol\tau_t=\lambda a\,s_t R\nabla_{\!s}Y_\ell$, is then linear in $\lambda a$. The coefficients depend on $\ell$, $\rho_g$, $\mu_g$, $\lambda$ and on the ratio $P=q_gk_{\ell+1}(q_g)/k_\ell(q_g)$ only, because the derivatives of $k_\ell$ can be expressed by $k_\ell$ and $k_{\ell+1}$.

\emph{Eigenvalue shift.} The equation of the mode in vacuum is $M(\lambda^{2}+\omega_R^{2})a=0$ up to the viscous terms, with the modal mass per unit area $M=\rho R/\ell$ for the normalization of $\boldsymbol\xi$. The gas adds the generalized force $\int\boldsymbol\tau\cdot\boldsymbol\xi\,\mathrm dS/\int Y_\ell^{2}\,\mathrm dS=\lambda a\,[s_n+(\ell+1)s_t]$, where the factor $\ell+1$ results from $\int|R\nabla_{\!s}Y_\ell|^{2}\mathrm dS=\ell(\ell+1)\int Y_\ell^{2}\mathrm dS$. To first order, the eigenvalue then shifts by
\begin{equation}
  \Delta\lambda_g=\frac{\ell\,\lambda\,[s_n+(\ell+1)s_t]}{2i\omega\,\rho R},
\end{equation}
where $2i\omega$ replaces $2\lambda$; for the Lamb oscillator $\lambda^{2}+2\Gamma_{\mathrm L}\lambda+\omega_R^{2}=0$ the exact factor is $2(\lambda+\Gamma_{\mathrm L})=2i\omega$. With the explicit $s_n$ and $s_t$ this is Eq.~\eqref{eq:gas}; $\operatorname{Re}\Delta\lambda_g<0$, since the gas adds damping. The algebra was carried out with a computer-algebra system, and the result was checked against the numerical evaluation of the stresses with the Bessel functions to ten digits.

\emph{Perturbative correction.} The determinant $D(\lambda,\epsilon)$ of the drop in the gas is that of Appendix~\ref{app:check} with the gas traction, multiplied by a parameter $\epsilon$, subtracted in the two stress conditions; it is quadratic in $\epsilon$. With $(\nu,\sigma)$ obtained from the current $\lambda_c$ by the exact inversion, $D(\lambda_c,0)=0$, and implicit differentiation of $D(\lambda(\epsilon),\epsilon)=0$ gives the eigenvalue shift caused by the gas, $\lambda(1)-\lambda(0)\approx\lambda'+\lambda''/2$, with $\lambda'=-D_\epsilon/D_\lambda$ and $\lambda''=-(D_{\epsilon\epsilon}+2D_{\epsilon\lambda}\lambda'+D_{\lambda\lambda}\lambda'^{2})/D_\lambda$ at $(\lambda_c,0)$; the first-order refinement keeps $\lambda'$ only. The shift is subtracted from the measured $\lambda$ to give a new $\lambda_c$, and the procedure is applied twice; further passes change the viscosity by less than $3\times10^{-7}$.

\emph{Verification.} The exact eigenvalue of a viscous drop in a viscous gas was computed from the $3\times3$ determinant of Appendix~\ref{app:check} with the gas stresses added to the stress conditions, the gas being eliminated by the same outer solution. The gas effect obtained from it agrees with Eq.~\eqref{eq:gas} up to a relative difference of order $\delta/R$, which comes from the tangential coupling with the vortical layer inside the drop (about 6\,\% of the gas effect for Ni at $\Oh=1.3\times10^{-3}$, and proportional to $\Oh^{1/2}$); the resulting error in the viscosity is shown in Fig.~\ref{fig:gas}. For a drop in a dense fluid ($\rho_g/\rho=\mu_g/\mu=0.1$) the exact frequency approaches Lamb's inviscid two-fluid value \cite{Lamb1932} as $\Oh\to0$, the difference decreasing as $\Oh^{1/2}$. An independent formulation with the gas amplitudes as additional unknowns ($5\times5$ determinant) gives the same roots.

\end{appendices}

\bibliography{refs}

\end{document}